\documentclass[pdflatex,sn-nature]{sn-jnl}
\usepackage{graphicx,amsmath,amssymb,booktabs,caption}
\hypersetup{hypertexnames=false}
\usepackage{CJKutf8}

\begin{document}
    \title[A potential massive black hole in AS~386]{A potential massive black hole in AS~386}
    \author[1,2]{\fnm{Shangyu} \sur{Wen} (\begin{CJK*}{UTF8}{gbsn}文尚宇\end{CJK*})}\email{shangyuwen@shao.ac.cn}
    \author*[1,2]{\fnm{Shilong} \sur{Liao} (\begin{CJK*}{UTF8}{gbsn}廖石龙\end{CJK*})}\email{shilongliao@shao.ac.cn}
    \affil[1]{
        \orgname{Shanghai Astronomical Observatory, Chinese Academy of Sciences},
        \orgaddress{\street{80 Nandan Road},
            \city{Shanghai},
            \postcode{200030},
            \country{China}
        }
    }
    \affil[2]{
        \orgname{School of Astronomy and Space Sciences, University of Chinese Academy of Sciences},
        \orgaddress{\street{No. 19(A) Yuquan Road},
            \city{Beijing},
            \postcode{100049},
            \country{China}
        }
    }

    \abstract{
        \textbf{Purpose:} The unseen companion of AS~386 is a black hole candidate. Uncertainty in the orbital inclination limits the mass estimate from spectroscopy. We aim to measure the inclination and constrain the companion mass.
        \textbf{Methods:} We combine \emph{Gaia} DR4 epoch astrometry with published radial velocities to determine the binary orbit. We derive the astrometric mass function assuming negligible companion flux. We use the orbital distance and the Geneva and MIST evolutionary models to reassess the mass of the visible star.
        \textbf{Results:} The astrometric data strongly favor an orbital model over a five-parameter model. The joint solution yields a nearly circular orbit with a period of approximately 131.26 days and a distance of $8.27^{+0.45}_{-0.41}$ kpc. The astrometric mass function is $8.69^{+1.65}_{-1.32}\,\mathrm{M}_{\odot}$. For a dark companion, this gives a conservative 95\% lower credible bound of $6.62\,\mathrm{M}_{\odot}$ on the companion mass, independent of the primary mass. After propagating uncertainties in the orbit and the evolutionary mass of the primary, we obtain companion masses of $22.22^{+3.16}_{-2.91}\,\mathrm{M}_{\odot}$ and $23.56^{+3.66}_{-3.05}\,\mathrm{M}_{\odot}$ based on the Geneva and MIST evolutionary models, respectively.
        \textbf{Conclusion:} The inferred mass supports the interpretation of the unseen companion in AS~386 as a massive black hole.
    }


\maketitle

\section{Introduction}
The masses of stellar-mass black holes (BHs) constrain the evolution of massive stars and the formation of compact objects.
Dynamical measurements of BHs in transient low-mass X-ray binaries have suggested a relatively narrow mass distribution centered on $7.8\,\mathrm{M}_{\odot}$ \cite{2010ApJ...725.1918O}.
In contrast, gravitational wave observations have revealed merging BHs spanning a much broader mass range, including objects with masses of several tens of solar masses \cite{2026ApJ..1005L..51A}.
Among Galactic binaries, Cygnus X-1 hosts a BH of $21.2\pm2.2\,\mathrm{M}_{\odot}$ \cite{2021Sci...371.1046M},
while \emph{Gaia} BH3 contains a $32.70\pm0.82\,\mathrm{M}_{\odot}$ BH with a metal-poor stellar companion \cite{2024A&A...686L...2G}. Dynamical mass measurements across stellar environments provide a test of models for the formation and evolution of massive BHs.

Identifying stellar-mass BHs in dormant binaries remains challenging. Spectroscopic observations can reveal an unseen companion through the radial velocity (RV) variations of the visible star. However, a single-lined spectroscopic orbit provides a mass function depending on both component masses and the inclination. Astrometry measures the inclination independently, so a joint fit to astrometry and RVs tightens the constraint on the companion mass. \emph{Gaia} BH1 and \emph{Gaia} BH2 were initially identified as BH candidates from the \emph{Gaia} DR3 non-single-star (NSS) catalog and subsequently confirmed through the NSS solutions and follow-up RVs \cite{2023MNRAS.518.1057E,2023MNRAS.521.4323E}. \emph{Gaia} BH3 was discovered using pre-release \emph{Gaia} DR4 epoch astrometry and RVs \cite{2024A&A...686L...2G}. The \emph{Gaia} DR4 epoch astrometry and epoch RVs allow joint orbital fits for other BH candidates.

AS~386 (\emph{Gaia} DR4 2061686870220386816, IRAS 20090+3809) is a candidate host of a massive BH. Through spectroscopic and photometric monitoring, Khokhlov et al. \cite{2018ApJ...856..158K} established that AS~386 is a binary exhibiting the B[e] phenomenon.
They detected periodic RV variations of the visible B-type star and derived a nearly circular orbital solution with a period of 131.27 days and a spectroscopic mass function of $1.9\pm0.3\,\mathrm{M}_{\odot}$. Based on an estimated distance of $2.4\pm0.3$ kpc, they adopted a visible-star mass of $7\pm1\,\mathrm{M}_{\odot}$ and inferred a minimum companion mass of approximately $7\,\mathrm{M}_{\odot}$. They found no spectral features attributable to a companion of this mass and proposed that it is a BH.
They also suggested that the circumstellar material originated from a previous process of substantial binary mass transfer.
Later, Miroshnichenko et al. \cite{2023Galax..11...36M} suggested that the mass of the visible star in AS~386 may be overestimated by single-star evolutionary models if it has undergone binary mass transfer. They also proposed that the companion could instead be a rapidly rotating B-type star.
These uncertainties motivate the need for dynamical constraints that do not rely on the evolutionary mass of the visible star.

Using the \emph{Gaia} DR3 parallax, Zhao et al. \cite{2023MNRAS.525.1498Z} inferred a larger distance of $5.9^{+0.5}_{-0.4}$ kpc.
The larger distance implies a higher intrinsic luminosity for the visible star and motivates a reassessment of its mass and evolutionary properties. However, the evolutionary history of the system remains uncertain. An orbital solution allows us to determine the astrometric mass function. For a companion that contributes negligible light, this function sets a lower bound on the companion mass independently of the primary mass.

\emph{Gaia} DR4 covers approximately 5.5 years of observations\footnote{\url{https://www.cosmos.esa.int/web/gaia/dr4}}, corresponding to about 15 orbital cycles of AS~386. This temporal coverage provides an opportunity to determine the astrometric orbit and break the inclination degeneracy in the spectroscopic mass function. We combine \emph{Gaia} DR4 epoch astrometry with published RVs to obtain a joint orbital solution under the dark-companion assumption. From this solution, we derive the astrometric mass function and investigate how the inferred companion mass depends on the adopted mass of the visible star. We further reassess the mass of the visible star using our revised distance and the stellar evolutionary approach adopted by Khokhlov et al. \cite{2018ApJ...856..158K}.
We use these constraints to test whether the companion mass in AS~386 exceeds $10\,\mathrm{M}_{\odot}$ under the dark-companion assumption.

\section{Results}
\subsection{Astrometric detection of orbital motion}

We fitted the 917 along-scan (AL) measurements from \emph{Gaia} DR4 epoch astrometry with a five-parameter astrometric model (\texttt{5p}) and an astrometric orbital model (\texttt{ast}) that includes Keplerian motion. For the orbital fit, we adopted a uniform period prior within 5\% of the spectroscopic period reported by Khokhlov et al. \cite{2018ApJ...856..158K}.

The Bayesian information criterion (BIC) strongly favors the \texttt{ast} model over the \texttt{5p} model, with  $\Delta\mathrm{BIC}=\mathrm{BIC}_{\mathrm{5p}} -\mathrm{BIC}_{\mathrm{ast}}=365.4$. The median astrometric jitter decreases from 0.100 to 0.055 mas. Figure~\ref{fig:orbit}a,b compares the AL residuals of the two models.

The \texttt{ast} model yields an orbital period of $130.875^{+0.232}_{-0.229}$ days, consistent with the spectroscopic period reported by Khokhlov et al. \cite{2018ApJ...856..158K}. The posterior period distribution is much narrower than the adopted prior. The \texttt{ast} model constrains the inclination to $\cos i=-0.839^{+0.082}_{-0.089}$. The fitted parameters and fit statistics are listed in Table~\ref{tab:orbit} and Supplementary Table~\ref{tab:orbit_suppl}.

\begin{table}[!h]
    \centering
    \caption{
        \textbf{Orbital parameters and fit statistics of AS~386.} Parameter estimates are given as posterior medians and central 68\% credible intervals. Circular statistics are used for angular parameters. The mass functions and the RV semi-amplitude predicted from astrometry assume a dark companion.
        \textsuperscript{a} The longitude of the ascending node is defined modulo $\pi$ for the \texttt{ast} model.
        \textsuperscript{b} The RV semi-amplitude predicted by the \texttt{ast} model.
        \textsuperscript{c} The $F_2$ statistic is calculated using the measurement uncertainties without the jitter terms.
        \textsuperscript{d} BIC values are directly comparable only between models fitted to the same observations.
    }
    \label{tab:orbit}
    \small
    \begin{tabular}{l|cccc}
        \toprule
        Parameter & \texttt{5p} & \texttt{rv} & \texttt{ast} & \texttt{ast+rv} \\
        \midrule
        $P$ (d) & -- & $131.286^{+0.068}_{-0.070}$ & $130.875^{+0.232}_{-0.229}$ & $131.259^{+0.066}_{-0.068}$ \\
        $e$ & -- & $0.020^{+0.020}_{-0.014}$ & $0.048^{+0.051}_{-0.034}$ & $0.020^{+0.020}_{-0.014}$ \\
        $\cos i$ & -- & -- & $-0.839^{+0.082}_{-0.089}$ & $-0.793^{+0.029}_{-0.026}$ \\
        $\Omega$ (rad)\textsuperscript{a} & -- & -- & $1.153^{+0.299}_{-0.309}$ & $1.303^{+0.059}_{-0.059}$ \\
        $\omega$ (rad) & -- & $2.441^{+1.413}_{-1.231}$ & $2.419^{+1.920}_{-1.964}$ & $2.556^{+1.344}_{-1.220}$ \\
        $a_0$ (mas) & -- & -- & $0.1234^{+0.0071}_{-0.0067}$ & $0.1258^{+0.0046}_{-0.0046}$ \\
        $\varpi$ (mas) & $0.1272^{+0.0079}_{-0.0080}$ & -- & $0.1218^{+0.0064}_{-0.0064}$ & $0.1210^{+0.0063}_{-0.0062}$ \\
        $K_1$ (km s$^{-1}$)\textsuperscript{b} & -- & $52.54^{+1.11}_{-1.11}$ & $45.91^{+11.37}_{-15.60}$ & $52.45^{+1.09}_{-1.09}$ \\
        $f_M$ ($M_\odot$) & -- & -- & $8.14^{+2.04}_{-1.66}$ & $8.69^{+1.65}_{-1.32}$ \\
        $J_{\mathrm{AL}}$ (mas) & $0.100^{+0.004}_{-0.004}$ & -- & $0.055^{+0.005}_{-0.005}$ & $0.055^{+0.005}_{-0.005}$ \\
        $J_{\mathrm{RV}}$ (km s$^{-1}$) & -- & $3.74^{+0.74}_{-0.59}$ & -- & $3.74^{+0.74}_{-0.59}$ \\
        $F_2$\textsuperscript{c} & 18.463 & 9.218 & 6.839 & 9.220 \\
        BIC\textsuperscript{d} & -964.6 & 168.4 & -1330.0 & -1167.3 \\
        \bottomrule
    \end{tabular}
\end{table}

\subsection{Joint astrometric and spectroscopic orbital solution}

Khokhlov et al. \cite{2018ApJ...856..158K} reported 30 spectroscopic observations spanning approximately eight years, with 27 RVs available. Under the dark-companion assumption, we fitted a common Keplerian orbit to these 27 RV measurements and the \emph{Gaia} DR4 epoch astrometry.

The \texttt{ast+rv} model yields a nearly circular orbit with a period of approximately 131.26 days and $\cos i=-0.793^{+0.029}_{-0.026}$, corresponding to an inclination of approximately $142.5^\circ$. Adding the RV measurements narrows the central 68\% credible interval for $\cos i$ by a factor of approximately 3.1 relative to the \texttt{ast} model (Table~\ref{tab:orbit}).

\begin{figure}[!h]
    \centering
    \includegraphics[width=\textwidth]{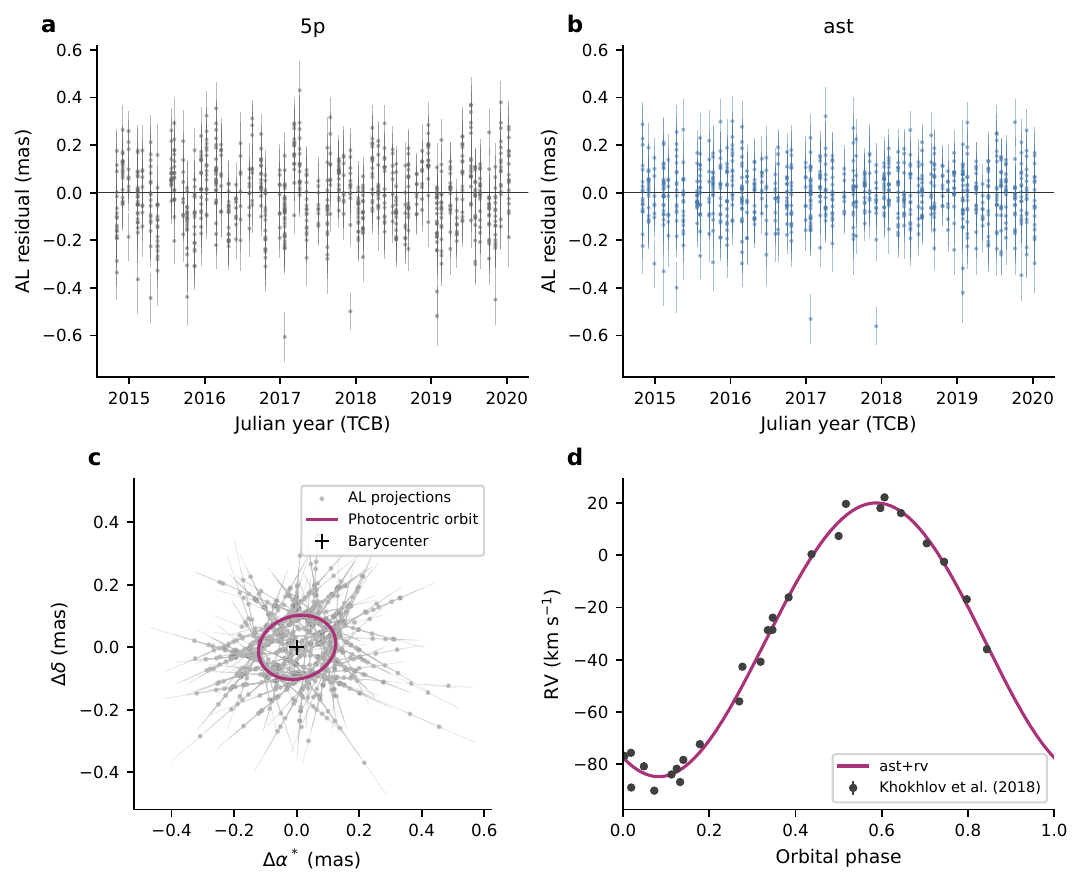}
    \caption{
        \textbf{Astrometric and spectroscopic orbital solution of AS~386.}
        \textbf{a,b}, Along-scan (AL) residuals of the \texttt{5p} and \texttt{ast} models, respectively.
        \textbf{c}, Photocentric orbit derived from the \texttt{ast+rv} model. Each grey point shows the fitted orbital position at an observation epoch plus the AL residual projected onto the celestial tangent plane. The grey lines indicate the AL measurement uncertainties. The magenta curve shows the fitted photocentric orbit, and the black cross marks the barycenter.
        \textbf{d}, Phase-folded RV measurements from Khokhlov et al. \cite{2018ApJ...856..158K} and the fitted RV curve from the \texttt{ast+rv} model. The curves and residuals for each model are calculated from the retained posterior sample with the highest likelihood. The error bars represent the measurement uncertainties without the fitted jitter terms.
    }
    \label{fig:orbit}
\end{figure}

The orbital parameters of the \texttt{ast+rv} solution are consistent with the corresponding constraints from the separate \texttt{rv} and \texttt{ast} solutions. The fitted photocentric orbit and phase-folded RV curve are shown in Fig.~\ref{fig:orbit}c,d.

The joint solution gives a parallax of $\varpi=0.1210^{+0.0063}_{-0.0062}$ mas, slightly smaller than the \emph{Gaia} DR4 parallax of $0.1272\pm0.0075$ mas. Our fitted parallax corresponds to a distance of $8.27^{+0.45}_{-0.41}$ kpc, larger than the previous estimates of $2.4\pm0.3$ kpc by Khokhlov et al. \cite{2018ApJ...856..158K} and $5.9^{+0.5}_{-0.4}$ kpc by Zhao et al. \cite{2023MNRAS.525.1498Z}.

\subsection{Dynamical constraints on the companion mass}

Under the dark-companion assumption, the photocentric semi-major axis $a_0$ equals the primary's semi-major axis $a_1$. Kepler's third law gives the astrometric mass function
\begin{align}
    f_M
    = \frac{4\pi^2 (a_{1}^{\prime})^3}{GP^2}
    = \frac{M_2^3}{(M_1+M_2)^2},
    \label{eq:mass_function}
\end{align}
where $a_1^{\prime}=a_1/\varpi$ is the primary's physical semi-major axis, and $M_1$ and $M_2$ are the masses of the visible star and the unseen companion, respectively.

\begin{figure}[!h]
    \centering
    \includegraphics[width=\textwidth]{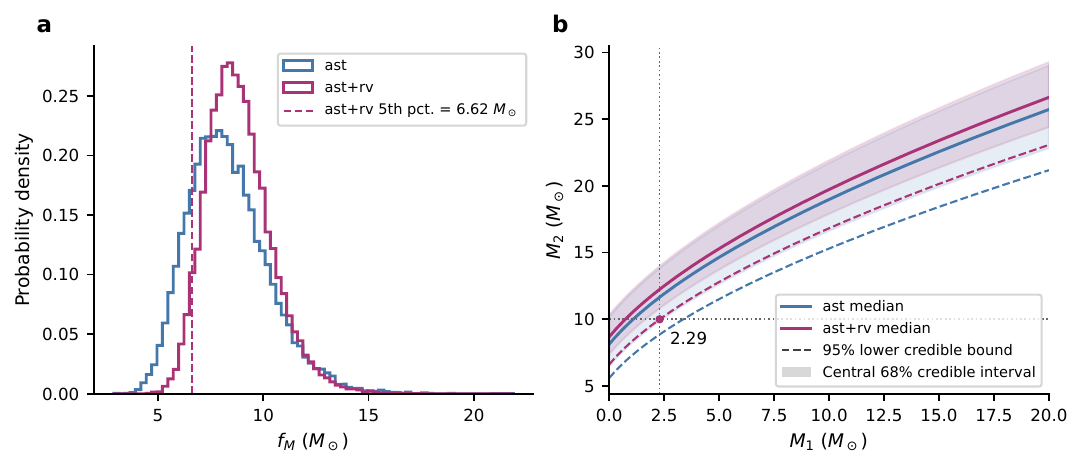}
    \caption{
        \textbf{Dynamical constraints on the companion mass of AS~386.}
        \textbf{a}, Posterior distributions of the astrometric mass function $f_M$ from the \texttt{ast} (blue) and \texttt{ast+rv} (magenta) models. The vertical dashed line marks the fifth percentile of $f_M$ from the \texttt{ast+rv} model.
        \textbf{b}, Companion mass $M_2$ as a function of the adopted primary mass $M_1$. Solid curves represent the posterior medians, shaded regions indicate the central 68\% credible intervals, and dashed curves represent the 95\% lower credible bounds. The dotted lines and magenta dot mark the primary mass $M_1=2.29\,\mathrm{M}_{\odot}$ at which the 95\% lower credible bound from the \texttt{ast+rv} model reaches $M_2=10\,\mathrm{M}_{\odot}$.
    }
    \label{fig:dynamical_mass}
\end{figure}

The \texttt{ast} and \texttt{ast+rv} models yield $f_M=8.14^{+2.04}_{-1.66}\,\mathrm{M}_{\odot}$ and $8.69^{+1.65}_{-1.32}\,\mathrm{M}_{\odot}$, respectively. Figure.~\ref{fig:dynamical_mass}a shows the two posterior distributions. Since $M_2>f_M$ for any positive $M_1$, the fifth percentile of $f_M$ from the \texttt{ast+rv} model gives a conservative 95\% lower credible bound of $6.62\,\mathrm{M}_{\odot}$ on the companion mass, independent of the adopted mass of the visible star.

To determine how the companion mass depends on the adopted primary mass, we solved Eq.~\eqref{eq:mass_function} over a range of $M_1$ (Fig.~\ref{fig:dynamical_mass}b). For $M_1$ above $2.3\,\mathrm{M}_{\odot}$, the \texttt{ast+rv} model gives a companion mass exceeding $10\,\mathrm{M}_{\odot}$ with a posterior probability of at least 95\%. Fixing the primary mass at $M_1=7\,\mathrm{M}_{\odot}$, as estimated by Khokhlov et al. \cite{2018ApJ...856..158K}, we obtain a companion mass of $M_2=17.20^{+2.03}_{-1.68}\,\mathrm{M}_{\odot}$.

\subsection{Revised mass of the visible star}

\begin{figure}[!h]
    \centering
    \includegraphics[width=\textwidth]{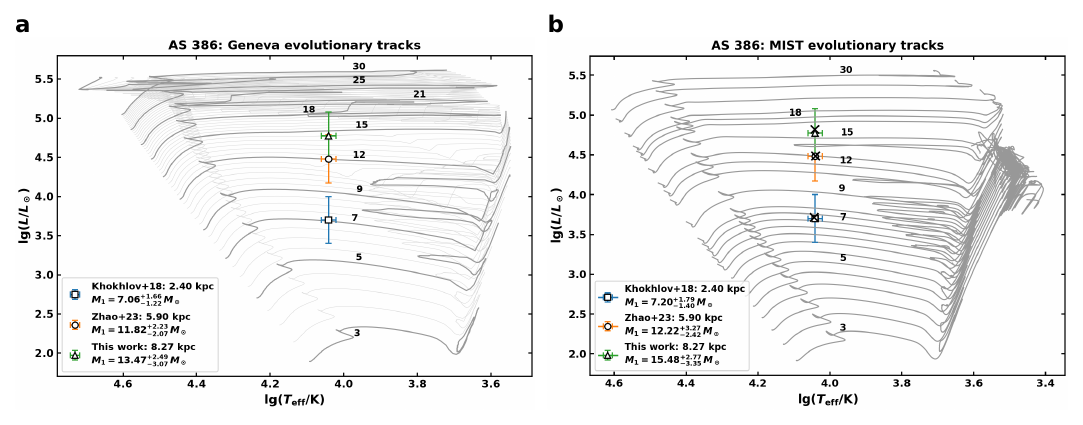}
    \caption{
        \textbf{Evolutionary mass estimates of the visible star in AS~386.} Hertzsprung--Russell diagrams showing the Geneva (\textbf{a}) and MIST (\textbf{b}) evolutionary tracks at solar metallicity. The blue square, orange circle, and green triangle represent the stellar parameters at the distances reported by Khokhlov et al. \cite{2018ApJ...856..158K}, Zhao et al. \cite{2023MNRAS.525.1498Z}, and the distance from the \texttt{ast+rv} model, respectively. The error bars indicate the uncertainties in effective temperature and luminosity. The numbers along the Geneva tracks indicate the initial stellar masses in units of $\mathrm{M}_{\odot}$. The black crosses in \textbf{b} mark the best-fitting evolutionary models. The current stellar masses in the legends are given as the medians and central 68\% intervals of the Monte Carlo mass distributions.}
    \label{fig:hr_diagram}
\end{figure}

Following Khokhlov et al. \cite{2018ApJ...856..158K}, we estimated the mass of the visible star using the Geneva stellar evolutionary tracks \cite{2012A&A...537A.146E}. We repeated the analysis with the MESA Isochrones and Stellar Tracks (MIST) models \cite{2016ApJ...823..102C}. Figure~\ref{fig:hr_diagram} shows the position of the visible star in the Hertzsprung--Russell (HR) diagram for the three adopted distances.

Both sets of evolutionary models reproduce the original mass estimate of approximately $7\,\mathrm{M}_{\odot}$ at a distance of 2.4 kpc and yield higher stellar masses at larger distances (Supplementary Table~\ref{tab:evolution_mass}).

At the distance inferred from the \texttt{ast+rv} solution, the visible star has a luminosity of $\lg(L/L_\odot)=4.77\pm0.30$. The corresponding current stellar masses are $13.47^{+2.49}_{-3.07}\,\mathrm{M}_{\odot}$ from the Geneva models and $15.48^{+2.77}_{-3.35}\,\mathrm{M}_{\odot}$ from the MIST models.

Both estimates rely on single-star evolutionary models. If the visible star is overluminous for its current mass as a result of previous mass transfer \cite{2023Galax..11...36M}, its actual mass may be lower than these estimates.

\subsection{Mass of the unseen companion}

\begin{figure}[!h]
    \centering
    \includegraphics[width=0.7\textwidth]{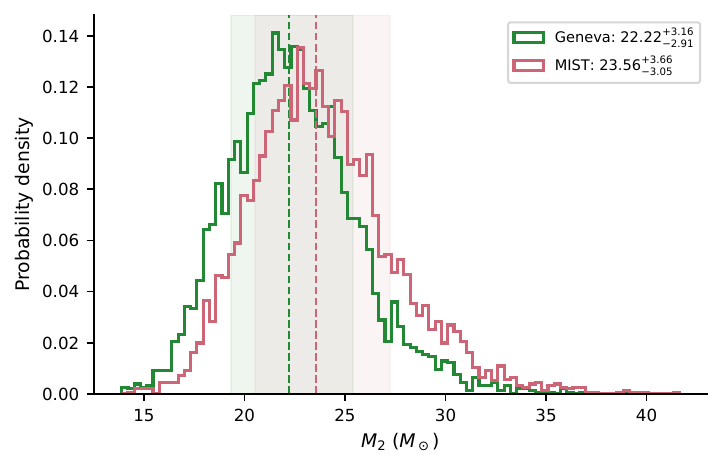}
    \caption{
        \textbf{Mass distributions of the unseen companion in AS~386.} The distributions are obtained by combining posterior samples from the \texttt{ast+rv} model with the primary mass estimates from the Geneva (green) and MIST (pink) evolutionary models under the dark-companion assumption. The vertical dashed lines indicate the medians, and the shaded regions represent the central 68\% intervals of the mass distributions.
    }
    \label{fig:companion_mass}
\end{figure}

We combined the astrometric mass function from the \texttt{ast+rv} model with the evolutionary mass estimates of the visible star to determine the companion mass. We propagated the uncertainties in both the orbital solution and the primary mass estimate, accounting for their common dependence on parallax. The companion masses are $22.22^{+3.16}_{-2.91}\,\mathrm{M}_{\odot}$ and $23.56^{+3.66}_{-3.05}\,\mathrm{M}_{\odot}$ using the Geneva and MIST evolutionary models, respectively (Fig.~\ref{fig:companion_mass} and Supplementary Table~\ref{tab:evolution_mass}).

\section{Discussion}

\subsection{Nature of the unseen companion}

Khokhlov et al. \cite{2018ApJ...856..158K} proposed that AS~386 hosts a BH based on its large spectroscopic mass function and the absence of spectral features from the companion. Our joint astrometric and spectroscopic solution constrains the inclination. Under the dark-companion assumption, we obtain a 95\% lower credible bound of $6.62\,\mathrm{M}_{\odot}$ on the companion mass, independent of the mass of the visible star.

Past mass transfer could affect the inferred masses of both stars. Miroshnichenko et al. \cite{2023Galax..11...36M} suggested that the visible star could be a former mass donor that has retained a high luminosity despite substantial mass loss, while the companion could be a rapidly rotating B-type star with shallow absorption lines. However, a decreased estimate on the visible-star mass does not necessarily imply a low-mass companion. Within our dark-companion model, even for a visible-star mass of $2.3\,\mathrm{M}_{\odot}$, the companion mass exceeds $10\,\mathrm{M}_{\odot}$ with a posterior probability of approximately 95\% (Fig.~\ref{fig:dynamical_mass}b).

The large inferred companion mass makes a BH a plausible interpretation if the companion contributes negligible flux in the \emph{Gaia} passband. However, astrometry measures the photocentric orbit rather than the orbit of the visible star, and these orbits generally differ when the companion contributes significant light. If independent constraints on the flux ratio and mass ratio can be obtained, a luminous-companion astrometric model (Wen et al., in prep.)
could constrain the individual stellar masses more tightly.

\subsection{AS~386 in the context of stellar-mass black holes}

If the BH interpretation is correct, AS~386 would host a more massive BH than those in \emph{Gaia} BH1 and \emph{Gaia} BH2, whose masses are approximately $9.6\,\mathrm{M}_{\odot}$ and $8.9\,\mathrm{M}_{\odot}$, respectively \cite{2023MNRAS.518.1057E,2023MNRAS.521.4323E}. The companion mass of $22$--$24\,\mathrm{M}_{\odot}$ inferred using single-star evolutionary models for the visible star is comparable to the BH mass of Cygnus X-1 ($21.2\pm2.2\,\mathrm{M}_{\odot}$) \cite{2021Sci...371.1046M}, but lower than that of \emph{Gaia} BH3 ($32.70\pm0.82\,\mathrm{M}_{\odot}$) \cite{2024A&A...686L...2G}. The visible stars in \emph{Gaia} BH1, BH2 and BH3 each have approximately one solar mass, whereas AS~386 contains a luminous B-type star with evidence of previous binary interaction.

For spectroscopic BH candidates such as AS~386, \emph{Gaia} epoch astrometry constrains the inclination and, under the dark-companion assumption, sets a lower bound on the companion mass independently of the evolutionary mass of the visible star. This independence matters in interacting and post-interaction binaries, where mass transfer may affect the relation between stellar mass and luminosity.

\section{Methods}

\subsection{Data}
\subsubsection{\emph{Gaia} DR4 epoch astrometry}

We obtained \emph{Gaia} DR4 epoch astrometry of AS~386 (\emph{Gaia} DR4 2061686870220386816). The dataset contains 1120 individual CCD along-scan (AL) measurements. We retained only measurements flagged as \texttt{used\_by\_agis\_al=true}, leaving 917 AL measurements from 104 field-of-view transits spanning 5.19 years. For each AL measurement, we used the observation time, AL abscissa, corresponding uncertainty, scan position angle and AL parallax factor provided in the epoch astrometry table. We applied barycentric time corrections to convert the observation times to BJD TCB. We adopted J2017.5 ($\mathrm{BJD}_{\mathrm{TCB}}=2457936.875$) as the reference epoch for all astrometric and orbital solutions, in agreement with \emph{Gaia} DR4.

\subsubsection{Radial velocity measurements}

We adopted the RV measurements of the visible B-type star from Table 3 of Khokhlov et al. \cite{2018ApJ...856..158K}. Of the 30 observations, 27 yielded RVs between November 2009 and November 2017, spanning 8.06 years. Khokhlov et al. \cite{2018ApJ...856..158K} did not list uncertainties for individual RVs but reported typical uncertainties of 1--2 km s$^{-1}$. We therefore assigned an uncertainty of 1.5 km s$^{-1}$ to each measurement and included an additional RV jitter term to account for excess scatter.

The observation times are reported as Julian dates ($\mathrm{JD}-2450000$), without an explicit time scale or reference position. We treated these dates as BJD TCB. Differences between commonly used time scales and between topocentric and barycentric arrival times are of the order of a minute and several minutes, respectively, and are small relative to the orbital period of approximately 131 days. Although Figs.~3 and 4 of Khokhlov et al. \cite{2018ApJ...856..158K} refer to heliocentric velocities, the authors did not specify the velocity reference frame for Table~3. We treated the RVs in their Table~3 as barycentric velocities. The difference between heliocentric and barycentric velocities is typically of the order of 10 m s$^{-1}$\citep{2019MNRAS.487.1082C},
well below the adopted RV measurement uncertainties. We fitted a common systemic velocity and RV jitter to all measurements.

All 16 \emph{Gaia} DR4 epoch RVs for AS~386 have \texttt{rv\_validity\_flag=false}, so we excluded them from the fit.

\subsection{Astrometric and spectroscopic models}

We fitted four models: a five-parameter astrometric model (\texttt{5p}), an RV-only orbital model (\texttt{rv}), an astrometric orbital model (\texttt{ast}), and a joint astrometric and spectroscopic orbital model (\texttt{ast+rv}). The astrometric forward model follow Eq.~(D.2) of Wen et al. \cite{2026A&A...715A..50W}, and the RV forward model follow the Keplerian formulation described by Gosset et al. \cite{2025A&A...693A.124G}.

We assumed negligible companion flux in the \emph{Gaia} $G$ band, so that the photocentric semi-major axis $a_0$
equals the primary's semi-major axis $a_1$. The \texttt{ast+rv} model shares the orbital parameters $P$, $e$, $\omega$, and $\phi$ between the astrometric and RV predictions, where $\phi$ is the mean anomaly at the reference epoch. The RV semi-amplitude of the primary star is given by
\begin{align}
    K_1 = \frac{2\pi a_1^{\prime}\sin i}
    {P\sqrt{1-e^2}},
    \label{eq:rv_semi_amplitude}
\end{align}
where $a_1^{\prime}$ is the primary's physical semi-major axis, obtained from $a_1$ and the parallax $\varpi$ as $a_1^{\prime}/\mathrm{AU}=a_1/\varpi$ when both angular quantities are expressed in mas. While $K_1$ is a free parameter in the \texttt{rv} model, it is determined by the orbital elements and parallax in the \texttt{ast+rv} model.

\subsection{Orbital fitting and posterior sampling}

We assumed mutually independent Gaussian measurement errors and introduced astrometric and RV jitter terms, $J_{\mathrm{AL}}$ and $J_{\mathrm{RV}}$, to account for additional scatter. The effective variances are
\begin{align}
    s_{\mathrm{AL},j}^2=\sigma_{\mathrm{AL},j}^2 + J_{\mathrm{AL}}^2,\qquad s_{\mathrm{RV},j}^2=\sigma_{\mathrm{RV},j}^2 + J_{\mathrm{RV}}^2.
\end{align}
The joint log-likelihood is the sum of the astrometric and RV log-likelihoods.

We sampled the posterior distributions using the No-U-Turn sampler implemented in Octofitter \cite{2023AJ....166..164T}. The supplementary material describes the priors and sampling parameterizations (Supplementary Table~\ref{tab:priors}). We assessed convergence using the $\hat{R}$ statistic \cite{2021BayAn..16..667V}. All monitored parameters had $\hat{R}<1.01$, indicating convergence of the chains. We summarize the posterior distributions by their medians and central 68\% credible intervals.

We validated the orbital fitting pipeline on \emph{Gaia} BH1, BH2, and BH3 by reproducing their published orbital solutions and black hole masses (Wen \& Liao, in prep.).

We evaluated the Bayesian information criterion (BIC) following Liddle \cite{2007MNRAS.377L..74L},
\begin{align}
    \mathrm{BIC}=k\ln N-2\ln\mathcal{L}_{\max},
\end{align}
where $N$ is the number of measurements, $k$ is the number of free parameters including jitter terms, and $\ln\mathcal{L}_{\max}$ is the highest log-likelihood among the retained posterior samples. We also calculated the goodness-of-fit statistic $F_2$ following Halbwachs et al. \cite{2023A&A...674A...9H}, using the original measurement uncertainties without jitter and counting only the parameters entering the model predictions.

The fitting results and posterior distributions of the \texttt{ast} and \texttt{ast+rv} models are shown in Supplementary Figs.~\ref{fig:suppl_fit_ast}--\ref{fig:suppl_fit_ast_rv} and \ref{fig:suppl_corner_ast}--\ref{fig:suppl_corner_ast_rv}, respectively.

\subsection{Stellar evolutionary mass estimation}

We adopted the effective temperature $T_{\mathrm{eff}}=11000\pm500$ K and luminosity $\log(L/L_\odot)=3.7\pm0.3$ at a reference distance of $d_{\mathrm{ref}}=2.4$ kpc from Khokhlov et al. \cite{2018ApJ...856..158K}. For a revised distance $d$, we held the extinction-corrected bolometric flux fixed and rescaled the luminosity according to
\begin{align}
    \lg\frac{L(d)}{L_\odot}
    = 3.7+2\lg\frac{d}{d_{\mathrm{ref}}}.
\end{align}

Following Khokhlov et al. \cite{2018ApJ...856..158K}, we adopted the rotating Geneva evolutionary tracks \cite{2012A&A...537A.146E}, which assume solar metallicity and an initial rotation rate of $v_{\mathrm{ini}}/v_{\mathrm{crit}}=0.4$. For comparison, we also used MIST evolutionary tracks at solar metallicity \cite{2016ApJ...823..102C}. We interpolated the Geneva tracks onto an initial-mass grid with a spacing of $0.05\,\mathrm{M}_\odot$. For both sets of models, we determined the best-fitting evolutionary state by minimizing
\begin{align}
    \chi^2_{\rm evolution} =
    \left(\frac{\lg T_{\mathrm{eff,model}}-\lg T_{\mathrm{eff}}}{\sigma_{\lg T_{\mathrm{eff}}}}
    \right)^2
    +
    \left(\frac{\lg L_{\mathrm{model}}-\lg L}{\sigma_{\lg L}}\right)^2
\end{align}
for the Geneva model, we interpolated between adjacent points along each track. For the MIST models, we selected the grid point with the smallest $\chi^2_{\rm evolution}$.

At each distance, we generated 5000 Monte Carlo samples for each set of evolutionary models, adopting the effective temperature and luminosity uncertainties reported by Khokhlov et al. \cite{2018ApJ...856..158K}. At the original distance of 2.4 kpc, we used the published luminosity distribution directly. For the revised distances, we propagated the distance uncertainty when recalculating the luminosity. For the distance determined in this work, we drew samples from the \texttt{ast+rv} posterior. We recorded the current stellar mass of the best-fitting evolutionary model for each sample and report the 16th, 50th, and 84th percentiles of the resulting mass distribution.

\subsection{Companion mass determination}

We calculated the astrometric mass function $f_M$ using Eq.~\eqref{eq:mass_function} for each posterior sample of the \texttt{ast} and \texttt{ast+rv} models. For a fixed primary mass $M_1$, we numerically solved Eq.~\eqref{eq:mass_function} for $M_2$ in each orbital posterior sample. To propagate both orbital and evolutionary mass uncertainties at the distance derived from the \texttt{ast+rv} model, we paired each Monte Carlo primary-mass estimate with the orbital posterior sample from which its distance was drawn. We then solved Eq.~\eqref{eq:mass_function} using the paired values of $M_1$ and $f_M$, preserving their common dependence on parallax. We report the medians and central 68\% intervals of the resulting companion mass distributions.

\section*{Acknowledgments}
    This work has made use of data from the European Space Agency mission \emph{Gaia}\footnote{\url{https://www.cosmos.esa.int/gaia}}, processed by the \textit{Gaia} Data Processing and Analysis Consortium (DPAC)\footnote{\url{https://www.cosmos.esa.int/web/gaia/dpac/consortium}}. Funding for the DPAC has been provided by national institutions, in particular the institutions participating in the \textit{Gaia} Multilateral Agreement.

\section*{Funding}
    This work was supported by the National Key R\&D Program of China (Grant No. 2023YFA1607901), National Natural Science Foundation of China (NSFC) through grants 12673081, 12603104 and 12173069, the Talent Plan of Shanghai Branch, Chinese Academy of Sciences with No.CASSHB-QNPD-2023-016, the International Partnership Program of the Chinese Academy of Sciences (Grant No. 018GJHZ2025032FN).

\section*{Author contributions}
    SW developed the software, performed the data analysis, produced the figures, and wrote the original manuscript.
    SL contributed to the conceptualization of the study, derived the methodology, provided scientific guidance, participated in the interpretation of the results, and secured the funding supporting this work.
    All authors reviewed and edited the manuscript.

\section*{Competing interests}
    The authors declare no competing interests.

\section*{Code availability}
    We used Python and Julia for data analysis and orbital fitting. We used the following packages: \texttt{ArviZ} \cite{2026zndo..21885631M}, \texttt{astropy} \cite{2022ApJ...935..167A}, \texttt{corner} \cite{2016JOSS....1...24F}, \texttt{IPython} \cite{2007CSE.....9c..21P}, \texttt{isochrones} \cite{2015ascl.soft03010M}, \texttt{matplotlib} \cite{2007CSE.....9...90H}, \texttt{numpy} \cite{2020Natur.585..357H}, \texttt{Octofitter} \cite{2023AJ....166..164T}, \texttt{pandas} \cite{mckinney2010data}, and \texttt{scipy} \cite{2020NatMe..17..261V}.

\bibliography{ref}

@ARTICLE{2018ApJ...856..158K,
       author = {{Khokhlov}, S.~A. and {Miroshnichenko}, A.~S. and {Zharikov}, S.~V. and {Manset}, N. and {Arkharov}, A.~A. and {Efimova}, N. and {Klimanov}, S. and {Larionov}, V.~M. and {Kusakin}, A.~V. and {Kokumbaeva}, R.~I. and {Omarov}, Ch. T. and {Kuratov}, K.~S. and {Kuratova}, A.~K. and {Rudy}, R.~J. and {Laag}, E.~A. and {Crawford}, K.~B. and {Swift}, T.~K. and {Puetter}, R.~C. and {Perry}, R.~B. and {Chojnowski}, S.~D. and {Agishev}, A. and {Caton}, D.~B. and {Hawkins}, R.~L. and {Smith}, A.~B. and {Reichart}, D.~E. and {Kouprianov}, V.~V. and {Haislip}, J.~B.},
        title = "{Toward Understanding the B[e] Phenomenon. VII. AS 386, a Single-lined Binary with a Candidate Black Hole Component}",
      journal = {Astrophys. J.},
         year = 2018,
        month = apr,
       volume = {856},
       number = {2},
          eid = {158},
        pages = {158},
          doi = {10.3847/1538-4357/aab49d},
archivePrefix = {arXiv},
       eprint = {1803.03892},
 primaryClass = {astro-ph.SR},
       adsurl = {https://ui.adsabs.harvard.edu/abs/2018ApJ...856..158K}
}

@ARTICLE{2026A&A...714A.288B,
       author = {{Baycroft}, T.~A. and {Faria}, J.~P. and {Delisle}, J.-B.},
        title = "{Bayesian analysis of Gaia epoch astrometry and radial velocities with kima}",
      journal = {\aap},
         year = 2026,
        month = oct,
       volume = {714},
          eid = {A288},
        pages = {A288},
          doi = {10.1051/0004-6361/202661563},
       adsurl = {https://ui.adsabs.harvard.edu/abs/2026A&A...714A.288B}
}

@ARTICLE{2023A&A...674A...9H,
       author = {{Halbwachs}, Jean-Louis and {Pourbaix}, Dimitri and {Arenou}, Fr{\'e}d{\'e}ric and {Galluccio}, Laurent and {Guillout}, Patrick and {Bauchet}, Nathalie and {Marchal}, Olivier and {Sadowski}, Gilles and {Teyssier}, David},
        title = "{Gaia Data Release 3. Astrometric binary star processing}",
      journal = {\aap},
         year = 2023,
        month = jun,
       volume = {674},
          eid = {A9},
        pages = {A9},
          doi = {10.1051/0004-6361/202243969},
archivePrefix = {arXiv},
       eprint = {2206.05726},
 primaryClass = {astro-ph.SR},
       adsurl = {https://ui.adsabs.harvard.edu/abs/2023A&A...674A...9H}
}

@ARTICLE{2026A&A...715A..50W,
       author = {{Wen}, Shangyu and {Liao}, Shilong and {Qi}, Zhaoxiang and {Fu}, Zhensen and {Peng}, Xiyan and {Ding}, Ye and {Wu}, Qiqi and {Xu}, Qi and {Sun}, Xun and {Zhu}, Keyu and {Yu}, Yong},
        title = "{A pilot study on the astrometric capability of CSST: Detecting astrometric binaries with Gaia synergy via simulated data}",
      journal = {\aap},
         year = 2026,
        month = nov,
       volume = {715},
          eid = {A50},
        pages = {A50},
          doi = {10.1051/0004-6361/202558478},
       adsurl = {https://ui.adsabs.harvard.edu/abs/2026A&A...715A..50W}
}

@ARTICLE{2021BayAn..16..667V,
       author = {{Vehtari}, Aki and {Gelman}, Andrew and {Simpson}, Daniel and {Carpenter}, Bob and {B{\"u}rkner}, Paul-Christian},
        title = "{Rank-normalization, folding, and localization: An improved R-hat for assessing convergence of MCMC (with Discussion)}",
      journal = {Bayesian Analysis},
         year = 2021,
        month = jun,
       volume = {16},
       number = {2},
        pages = {667-718},
          doi = {10.1214/20-BA1221},
archivePrefix = {arXiv},
       eprint = {1903.08008},
 primaryClass = {stat.CO},
       adsurl = {https://ui.adsabs.harvard.edu/abs/2021BayAn..16..667V}
}

@ARTICLE{2025A&A...693A.124G,
       author = {{Gosset}, E. and {Damerdji}, Y. and {Morel}, T. and {Delchambre}, L. and {Halbwachs}, J.-L. and {Sadowski}, G. and {Pourbaix}, D. and {Sozzetti}, A. and {Panuzzo}, P. and {Arenou}, F.},
        title = "{Gaia Data Release 3: Spectroscopic binary-star orbital solutions: The SB1 processing chain}",
      journal = {\aap},
         year = 2025,
        month = jan,
       volume = {693},
          eid = {A124},
        pages = {A124},
          doi = {10.1051/0004-6361/202450600},
archivePrefix = {arXiv},
       eprint = {2410.14372},
 primaryClass = {astro-ph.SR},
       adsurl = {https://ui.adsabs.harvard.edu/abs/2025A&A...693A.124G}
}

@ARTICLE{2009MNRAS.396.1737P,
       author = {{P{\'a}l}, Andr{\'a}s},
        title = "{An analytical solution for Kepler's problem}",
      journal = {\mnras},
         year = 2009,
        month = jul,
       volume = {396},
       number = {3},
        pages = {1737-1742},
          doi = {10.1111/j.1365-2966.2009.14853.x},
archivePrefix = {arXiv},
       eprint = {0904.0324},
 primaryClass = {astro-ph.IM},
       adsurl = {https://ui.adsabs.harvard.edu/abs/2009MNRAS.396.1737P}
}

@ARTICLE{2016ApJ...823..102C,
       author = {{Choi}, Jieun and {Dotter}, Aaron and {Conroy}, Charlie and {Cantiello}, Matteo and {Paxton}, Bill and {Johnson}, Benjamin D.},
        title = "{Mesa Isochrones and Stellar Tracks (MIST). I. Solar-scaled Models}",
      journal = {\apj},
         year = 2016,
        month = jun,
       volume = {823},
       number = {2},
          eid = {102},
        pages = {102},
          doi = {10.3847/0004-637X/823/2/102},
archivePrefix = {arXiv},
       eprint = {1604.08592},
 primaryClass = {astro-ph.SR},
       adsurl = {https://ui.adsabs.harvard.edu/abs/2016ApJ...823..102C}
}

@ARTICLE{2023Galax..11...36M,
       author = {{Miroshnichenko}, Anatoly S. and {Zharikov}, Sergei V. and {Manset}, Nadine and {Khokhlov}, Serik A. and {Nodyarov}, Atilkhan S. and {Klochkova}, Valentina G. and {Danford}, Stephen and {Kuratova}, Aizhan K. and {Mennickent}, Ronald and {Chojnowski}, S. Drew and et al.},
        title = "{Recent Progress in Finding Binary Systems with the B[e] Phenomenon}",
      journal = {Galaxies},
         year = 2023,
        month = feb,
       volume = {11},
       number = {1},
          eid = {36},
        pages = {36},
          doi = {10.3390/galaxies11010036},
       adsurl = {https://ui.adsabs.harvard.edu/abs/2023Galax..11...36M}
}

@ARTICLE{2007CSE.....9c..21P,
       author = {{Perez}, Fernando and {Granger}, Brian E.},
        title = "{IPython: A System for Interactive Scientific Computing}",
      journal = {Computing in Science and Engineering},
         year = 2007,
        month = jan,
       volume = {9},
       number = {3},
        pages = {21-29},
          doi = {10.1109/MCSE.2007.53},
       adsurl = {https://scixplorer.org/abs/2007CSE.....9c..21P}
}

@software{2026zndo..21885631M,
       author = {{Martin}, Osvaldo A and {Abril-Pla}, Oriol and {Deklerk}, Jordan and {Axen}, Seth D. and {Carroll}, Colin and {Hartikainen}, Ari and {Vehtari}, Aki},
        title = "{ArviZ: a modular and flexible library for exploratory analysis of Bayesian models}",
         year = 2026,
        month = aug,
          eid = {10.5281/zenodo.21885631},
          doi = {10.5281/zenodo.21885631},
      version = {v1.3.0},
    publisher = {Zenodo},
       adsurl = {https://scixplorer.org/abs/2026zndo..21885631M}
}

@ARTICLE{2024A&A...686L...2G,
       author = {{Gaia Collaboration} and {Panuzzo}, P. and {Mazeh}, T. and {Arenou}, F. and {Holl}, B. and {Caffau}, E. and {Jorissen}, A. and {Babusiaux}, C. and {Gavras}, P. and {Sahlmann}, J. and {Bastian}, U. and {Wyrzykowski}, {\L}. and {Eyer}, L. and {Leclerc}, N. and {Bauchet}, N. and {Bombrun}, A. and {Mowlavi}, N. and {Seabroke}, G.~M. and {Teyssier}, D. and {Balbinot}, E. and {Helmi}, A. and {Brown}, A.~G.~A. and {Vallenari}, A. and {Prusti}, T. and {de Bruijne}, J.~H.~J. and {Barbier}, A. and {Biermann}, M. and {Creevey}, O.~L. and {Ducourant}, C. and {Evans}, D.~W. and {Guerra}, R. and {Hutton}, A. and {Jordi}, C. and {Klioner}, S.~A. and {Lammers}, U. and {Lindegren}, L. and {Luri}, X. and {Mignard}, F. and {Nicolas}, C. and {Randich}, S. and {Sartoretti}, P. and {Smiljanic}, R. and {Tanga}, P. and {Walton}, N.~A. and {Aerts}, C. and {Bailer-Jones}, C.~A.~L. and {Cropper}, M. and {Drimmel}, R. and {Jansen}, F. and {Katz}, D. and {Lattanzi}, M.~G. and {Soubiran}, C. and {Th{\'e}venin}, F. and {van Leeuwen}, F. and {Andrae}, R. and {Audard}, M. and {Bakker}, J. and {Blomme}, R. and {Casta{\~n}eda}, J. and {De Angeli}, F. and {Fabricius}, C. and {Fouesneau}, M. and {Fr{\'e}mat}, Y. and {Galluccio}, L. and {Guerrier}, A. and {Heiter}, U. and {Masana}, E. and {Messineo}, R. and {Nienartowicz}, K. and {Pailler}, F. and {Riclet}, F. and {Roux}, W. and {Sordo}, R. and {Gracia-Abril}, G. and {Portell}, J. and {Altmann}, M. and {Benson}, K. and {Berthier}, J. and {Burgess}, P.~W. and {Busonero}, D. and {Busso}, G. and {Cacciari}, C. and {C{\'a}novas}, H. and {Carrasco}, J.~M. and {Carry}, B. and {Cellino}, A. and {Cheek}, N. and {Clementini}, G. and {Damerdji}, Y. and {Davidson}, M. and {de Teodoro}, P. and {Delchambre}, L. and {Dell'Oro}, A. and {Fraile Garcia}, E. and {Garabato}, D. and {Garc{\'\i}a-Lario}, P. and {Haigron}, R. and {Hambly}, N.~C. and {Harrison}, D.~L. and {Hatzidimitriou}, D. and {Hern{\'a}ndez}, J. and {Hestroffer}, D. and {Hodgkin}, S.~T. and {Jamal}, S. and {Jevardat de Fombelle}, G. and {Jordan}, S. and {Krone-Martins}, A. and {Lanzafame}, A.~C. and {L{\"o}ffler}, W. and {Lorca}, A. and {Marchal}, O. and {Marrese}, P.~M. and {Moitinho}, A. and {Muinonen}, K. and {Nu{\~n}ez Campos}, M. and {Oreshina-Slezak}, I. and {Osborne}, P. and {Pancino}, E. and {Pauwels}, T. and {Recio-Blanco}, A. and {Riello}, M. and {Rimoldini}, L. and {Robin}, A.~C. and {Roegiers}, T. and {Sarro}, L.~M. and {Schultheis}, M. and {Smith}, M. and {Sozzetti}, A. and {Utrilla}, E. and {van Leeuwen}, M. and {Weingrill}, K. and {Abbas}, U. and {{\'A}brah{\'a}m}, P. and {Abreu Aramburu}, A. and {Ahmed}, S. and {Altavilla}, G. and {{\'A}lvarez}, M.~A. and {Anders}, F. and {Anderson}, R.~I. and {Anglada Varela}, E. and {Antoja}, T. and {Baig}, S. and {Baines}, D. and {Baker}, S.~G. and {Balaguer-N{\'u}{\~n}ez}, L. and {Balog}, Z. and {Barache}, C. and {Barros}, M. and {Barstow}, M.~A. and {Bartolom{\'e}}, S. and {Bashi}, D. and {Bassilana}, J.-L. and {Baudeau}, N. and {Becciani}, U. and {Bedin}, L.~R. and {Bellas-Velidis}, I. and {Bellazzini}, M. and {Beordo}, W. and {Bernet}, M. and {Bertolotto}, C. and {Bertone}, S. and {Bianchi}, L. and {Binnenfeld}, A. and {Blanco-Cuaresma}, S. and {Bland-Hawthorn}, J. and {Blazere}, A. and {Boch}, T. and {Bossini}, D. and {Bouquillon}, S. and {Bragaglia}, A. and {Braine}, J. and {Bratsolis}, E. and {Breedt}, E. and {Bressan}, A. and {Brouillet}, N. and {Brugaletta}, E. and {Bucciarelli}, B. and {Butkevich}, A.~G. and {Buzzi}, R. and {Camut}, A. and {Cancelliere}, R. and {Cantat-Gaudin}, T. and {Capilla Guilarte}, D. and {Carballo}, R. and {Carlucci}, T. and {Carnerero}, M.~I. and {Carretero}, J. and {Carton}, S. and {Casamiquela}, L. and {Casey}, A. and {Castellani}, M. and {Castro-Ginard}, A. and {Ceraj}, L. and {Cesare}, V. and {Charlot}, P. and {Chaudet}, C. and {Chemin}, L. and {Chiavassa}, A. and {Chornay}, N. and {Chosson}, D.},
        title = "{Discovery of a dormant 33 solar-mass black hole in pre-release Gaia astrometry}",
      journal = {Astron. Astrophys.},
         year = 2024,
        month = jun,
       volume = {686},
          eid = {L2},
        pages = {L2},
          doi = {10.1051/0004-6361/202449763},
archivePrefix = {arXiv},
       eprint = {2404.10486},
 primaryClass = {astro-ph.GA},
       adsurl = {https://ui.adsabs.harvard.edu/abs/2024A&A...686L...2G}
}

@ARTICLE{2023AJ....166..164T,
       author = {{Thompson}, William and {Lawrence}, Jensen and {Blakely}, Dori and {Marois}, Christian and {Wang}, Jason and {Giordano}, Mos{\'e} and {Brandt}, Timothy and {Johnstone}, Doug and {Ruffio}, Jean-Baptiste and {Ammons}, S. Mark and {Crotts}, Katie A. and {Do {\'O}}, Clarissa R. and {Gonzales}, Eileen C. and {Rice}, Malena},
        title = "{Octofitter: Fast, Flexible, and Accurate Orbit Modeling to Detect Exoplanets}",
      journal = {Astron. J.},
         year = 2023,
        month = oct,
       volume = {166},
       number = {4},
          eid = {164},
        pages = {164},
          doi = {10.3847/1538-3881/acf5cc},
archivePrefix = {arXiv},
       eprint = {2402.01971},
 primaryClass = {astro-ph.EP},
       adsurl = {https://ui.adsabs.harvard.edu/abs/2023AJ....166..164T}
}

@ARTICLE{2019MNRAS.487.1082C,
       author = {{Collier Cameron}, A. and {Mortier}, A. and {Phillips}, D. and {Dumusque}, X. and {Haywood}, R.~D. and {Langellier}, N. and {Watson}, C.~A. and {Cegla}, H.~M. and {Costes}, J. and {Charbonneau}, D. and et al.},
        title = "{Three years of Sun-as-a-star radial-velocity observations on the approach to solar minimum}",
      journal = {\mnras},
         year = 2019,
        month = jul,
       volume = {487},
       number = {1},
        pages = {1082-1100},
          doi = {10.1093/mnras/stz1215},
archivePrefix = {arXiv},
       eprint = {1904.12186},
 primaryClass = {astro-ph.SR},
       adsurl = {https://scixplorer.org/abs/2019MNRAS.487.1082C}
}

@software{2015ascl.soft03010M,
       author = {{Morton}, Timothy D.},
        title = "{isochrones: Stellar model grid package}",
 howpublished = {Astrophysics Source Code Library, record ascl:1503.010},
         year = 2015,
        month = mar,
          eid = {ascl:1503.010},
archivePrefix = {ascl},
       eprint = {1503.010},
       adsurl = {https://ui.adsabs.harvard.edu/abs/2015ascl.soft03010M}
}

@ARTICLE{2007MNRAS.377L..74L,
       author = {{Liddle}, Andrew R.},
        title = "{Information criteria for astrophysical model selection}",
      journal = {\mnras},
         year = 2007,
        month = may,
       volume = {377},
       number = {1},
        pages = {L74-L78},
          doi = {10.1111/j.1745-3933.2007.00306.x},
archivePrefix = {arXiv},
       eprint = {astro-ph/0701113},
 primaryClass = {astro-ph},
       adsurl = {https://ui.adsabs.harvard.edu/abs/2007MNRAS.377L..74L}
}

@ARTICLE{2013PASP..125...83E,
       author = {{Eastman}, Jason and {Gaudi}, B. Scott and {Agol}, Eric},
        title = "{EXOFAST: A Fast Exoplanetary Fitting Suite in IDL}",
      journal = {\pasp},
         year = 2013,
        month = jan,
       volume = {125},
       number = {923},
        pages = {83},
          doi = {10.1086/669497},
archivePrefix = {arXiv},
       eprint = {1206.5798},
 primaryClass = {astro-ph.IM},
       adsurl = {https://ui.adsabs.harvard.edu/abs/2013PASP..125...83E}
}

@article{2012A&A...537A.146E,
 author = {Ekstr{\"o}m, Sylvia and Georgy, Cyril and Eggenberger, Patrick and Meynet, Georges and Mowlavi, Nami and others},
 title = {Grids of stellar models with rotation. I. Models from 0.8 to 120 {$M_\odot$} at solar metallicity ({$Z = 0.014$})},
 journal = {Astron. Astrophys.},
 volume = {537}, pages = {A146}, year = {2012},
 doi = {10.1051/0004-6361/201117751},
 adsurl = {https://ui.adsabs.harvard.edu/abs/2012A&A...537A.146E}
}

@article{2023MNRAS.518.1057E,
 author = {El-Badry, Kareem and Rix, Hans-Walter and Quataert, Eliot and others},
 title = {A Sun-like star orbiting a black hole},
 journal = {Mon. Not. R. Astron. Soc.},
 volume = {518}, pages = {1057--1085}, year = {2023},
 doi = {10.1093/mnras/stac3140},
 adsurl = {https://ui.adsabs.harvard.edu/abs/2023MNRAS.518.1057E}
}

@article{2023MNRAS.521.4323E,
 author = {El-Badry, Kareem and Rix, Hans-Walter and Cendes, Yvette and others},
 title = {A red giant orbiting a black hole},
 journal = {Mon. Not. R. Astron. Soc.},
 volume = {521}, pages = {4323--4348}, year = {2023},
 doi = {10.1093/mnras/stad799},
 adsurl = {https://ui.adsabs.harvard.edu/abs/2023MNRAS.521.4323E}
}

@ARTICLE{2022ApJ...935..167A,
       author = {{Astropy Collaboration} and {Price-Whelan}, Adrian M. and {Lim}, Pey Lian and {Earl}, Nicholas and {Starkman}, Nathaniel and {Bradley}, Larry and {Shupe}, David L. and {Patil}, Aarya A. and {Corrales}, Lia and {Brasseur}, C.~E. and {N{\"o}the}, Maximilian and {Donath}, Axel and {Tollerud}, Erik and {Morris}, Brett M. and {Ginsburg}, Adam and {Vaher}, Eero and {Weaver}, Benjamin A. and {Tocknell}, James and {Jamieson}, William and {van Kerkwijk}, Marten H. and {Robitaille}, Thomas P. and {Merry}, Bruce and {Bachetti}, Matteo and {G{\"u}nther}, H. Moritz and {Aldcroft}, Thomas L. and {Alvarado-Montes}, Jaime A. and {Archibald}, Anne M. and {B{\'o}di}, Attila and {Bapat}, Shreyas and {Barentsen}, Geert and {Baz{\'a}n}, Juanjo and {Biswas}, Manish and {Boquien}, M{\'e}d{\'e}ric and {Burke}, D.~J. and {Cara}, Daria and {Cara}, Mihai and {Conroy}, Kyle E. and {Conseil}, Simon and {Craig}, Matthew W. and {Cross}, Robert M. and {Cruz}, Kelle L. and {D'Eugenio}, Francesco and {Dencheva}, Nadia and {Devillepoix}, Hadrien A.~R. and {Dietrich}, J{\"o}rg P. and {Eigenbrot}, Arthur Davis and {Erben}, Thomas and {Ferreira}, Leonardo and {Foreman-Mackey}, Daniel and {Fox}, Ryan and {Freij}, Nabil and {Garg}, Suyog and {Geda}, Robel and {Glattly}, Lauren and {Gondhalekar}, Yash and {Gordon}, Karl D. and {Grant}, David and {Greenfield}, Perry and {Groener}, Austen M. and {Guest}, Steve and {Gurovich}, Sebastian and {Handberg}, Rasmus and {Hart}, Akeem and {Hatfield-Dodds}, Zac and {Homeier}, Derek and {Hosseinzadeh}, Griffin and {Jenness}, Tim and {Jones}, Craig K. and {Joseph}, Prajwel and {Kalmbach}, J. Bryce and {Karamehmetoglu}, Emir and {Ka{\l}uszy{\'n}ski}, Miko{\l}aj and {Kelley}, Michael S.~P. and {Kern}, Nicholas and {Kerzendorf}, Wolfgang E. and {Koch}, Eric W. and {Kulumani}, Shankar and {Lee}, Antony and {Ly}, Chun and {Ma}, Zhiyuan and {MacBride}, Conor and {Maljaars}, Jakob M. and {Muna}, Demitri and {Murphy}, N.~A. and {Norman}, Henrik and {O'Steen}, Richard and {Oman}, Kyle A. and {Pacifici}, Camilla and {Pascual}, Sergio and {Pascual-Granado}, J. and {Patil}, Rohit R. and {Perren}, Gabriel I. and {Pickering}, Timothy E. and {Rastogi}, Tanuj and {Roulston}, Benjamin R. and {Ryan}, Daniel F. and {Rykoff}, Eli S. and {Sabater}, Jose and {Sakurikar}, Parikshit and {Salgado}, Jes{\'u}s and {Sanghi}, Aniket and {Saunders}, Nicholas and {Savchenko}, Volodymyr and {Schwardt}, Ludwig and {Seifert-Eckert}, Michael and {Shih}, Albert Y. and {Jain}, Anany Shrey and {Shukla}, Gyanendra and {Sick}, Jonathan and {Simpson}, Chris and {Singanamalla}, Sudheesh and {Singer}, Leo P. and {Singhal}, Jaladh and {Sinha}, Manodeep and {Sip{\H{o}}cz}, Brigitta M. and {Spitler}, Lee R. and {Stansby}, David and {Streicher}, Ole and {{\v{S}}umak}, Jani and {Swinbank}, John D. and {Taranu}, Dan S. and {Tewary}, Nikita and {Tremblay}, Grant R. and {de Val-Borro}, Miguel and {Van Kooten}, Samuel J. and {Vasovi{\'c}}, Zlatan and {Verma}, Shresth and {de Miranda Cardoso}, Jos{\'e} Vin{\'\i}cius and {Williams}, Peter K.~G. and {Wilson}, Tom J. and {Winkel}, Benjamin and {Wood-Vasey}, W.~M. and {Xue}, Rui and {Yoachim}, Peter and {Zhang}, Chen and {Zonca}, Andrea and {Astropy Project Contributors}},
        title = "{The Astropy Project: Sustaining and Growing a Community-oriented Open-source Project and the Latest Major Release (v5.0) of the Core Package}",
      journal = {Astrophys. J.},
         year = 2022,
        month = aug,
       volume = {935},
       number = {2},
          eid = {167},
        pages = {167},
          doi = {10.3847/1538-4357/ac7c74},
archivePrefix = {arXiv},
       eprint = {2206.14220},
 primaryClass = {astro-ph.IM},
       adsurl = {https://ui.adsabs.harvard.edu/abs/2022ApJ...935..167A}
}

@ARTICLE{2016JOSS....1...24F,
       author = {{Foreman-Mackey}, Daniel},
        title = "{corner.py: Scatterplot matrices in Python}",
      journal = {J. Open Source Softw.},
         year = 2016,
        month = jun,
       volume = {1},
        pages = {24},
          doi = {10.21105/joss.00024},
       adsurl = {https://ui.adsabs.harvard.edu/abs/2016JOSS....1...24F}
}

@ARTICLE{2007CSE.....9...90H,
       author = {{Hunter}, John D.},
        title = "{Matplotlib: A 2D Graphics Environment}",
      journal = {Comput. Sci. Eng.},
         year = 2007,
        month = may,
       volume = {9},
       number = {3},
        pages = {90-95},
          doi = {10.1109/MCSE.2007.55},
       adsurl = {https://ui.adsabs.harvard.edu/abs/2007CSE.....9...90H}
}

@ARTICLE{2020Natur.585..357H,
 title         = {Array programming with {NumPy}},
 author        = {Charles R. Harris and K. Jarrod Millman and St{\'{e}}fan J.
                 van der Walt and Ralf Gommers and Pauli Virtanen and David
                 Cournapeau and Eric Wieser and Julian Taylor and Sebastian
                 Berg and Nathaniel J. Smith and Robert Kern and Matti Picus
                 and Stephan Hoyer and Marten H. van Kerkwijk and Matthew
                 Brett and Allan Haldane and Jaime Fern{\'{a}}ndez del
                 R{\'{i}}o and Mark Wiebe and Pearu Peterson and Pierre
                 G{\'{e}}rard-Marchant and Kevin Sheppard and Tyler Reddy and
                 Warren Weckesser and Hameer Abbasi and Christoph Gohlke and
                 Travis E. Oliphant},
 year          = {2020},
 month         = sep,
 journal       = {Nature},
 volume        = {585},
 number        = {7825},
 pages         = {357--362},
 doi           = {10.1038/s41586-020-2649-2},
 publisher     = {Springer Science and Business Media {LLC}},
 url           = {https://doi.org/10.1038/s41586-020-2649-2},
 adsurl = {https://ui.adsabs.harvard.edu/abs/2020Natur.585..357H}
}

@inproceedings{mckinney2010data,
  author = {McKinney, Wes},
  title = {Data Structures for Statistical Computing in Python},
  pages = {56--61},
  bookpagination = {page},
  publisher = {SciPy},
  series = {Proceedings of the Python in Science Conference},
  editor = {{van der Walt}, St{\'e}fan and Millman, Jarrod},
  booktitle = {Proceedings of the 9th Python in Science Conference},
  year = {2010},
  doi = {10.25080/Majora-92bf1922-00a},
  booksubtitle = {SciPy 2010},
  eventtitle = {Python in Science Conference},
  venue = {Austin, Texas},
  eventdate = {June 28 - July 3 2010}
}

@ARTICLE{2020NatMe..17..261V,
       author = {{Virtanen}, Pauli and {Gommers}, Ralf and {Oliphant}, Travis E. and {Haberland}, Matt and {Reddy}, Tyler and {Cournapeau}, David and {Burovski}, Evgeni and {Peterson}, Pearu and {Weckesser}, Warren and {Bright}, Jonathan and {van der Walt}, St{\'e}fan J. and {Brett}, Matthew and {Wilson}, Joshua and {Millman}, K. Jarrod and {Mayorov}, Nikolay and {Nelson}, Andrew R.~J. and {Jones}, Eric and {Kern}, Robert and {Larson}, Eric and {Carey}, C.~J. and {Polat}, {\.I}lhan and {Feng}, Yu and {Moore}, Eric W. and {VanderPlas}, Jake and {Laxalde}, Denis and {Perktold}, Josef and {Cimrman}, Robert and {Henriksen}, Ian and {Quintero}, E.~A. and {Harris}, Charles R. and {Archibald}, Anne M. and {Ribeiro}, Ant{\^o}nio H. and {Pedregosa}, Fabian and {van Mulbregt}, Paul and {SciPy 1. 0 Contributors}},
        title = "{SciPy 1.0: fundamental algorithms for scientific computing in Python}",
      journal = {Nat. Methods},
         year = 2020,
        month = feb,
       volume = {17},
        pages = {261-272},
          doi = {10.1038/s41592-019-0686-2},
archivePrefix = {arXiv},
       eprint = {1907.10121},
 primaryClass = {cs.MS},
       adsurl = {https://ui.adsabs.harvard.edu/abs/2020NatMe..17..261V}
}

@ARTICLE{2010ApJ...725.1918O,
       author = {{{\"O}zel}, Feryal and {Psaltis}, Dimitrios and {Narayan}, Ramesh and {McClintock}, Jeffrey E.},
        title = "{The Black Hole Mass Distribution in the Galaxy}",
      journal = {\apj},
         year = 2010,
        month = dec,
       volume = {725},
       number = {2},
        pages = {1918-1927},
          doi = {10.1088/0004-637X/725/2/1918},
archivePrefix = {arXiv},
       eprint = {1006.2834},
 primaryClass = {astro-ph.GA},
       adsurl = {https://ui.adsabs.harvard.edu/abs/2010ApJ...725.1918O}
}

@ARTICLE{2021Sci...371.1046M,
       author = {{Miller-Jones}, James C.~A. and {Bahramian}, Arash and {Orosz}, Jerome A. and {Mandel}, Ilya and {Gou}, Lijun and {Maccarone}, Thomas J. and {Neijssel}, Coenraad J. and {Zhao}, Xueshan and {Zi{\'o}{\l}kowski}, Janusz and {Reid}, Mark J. and et al.},
        title = "{Cygnus X-1 contains a 21-solar mass black hole{\textemdash}Implications for massive star winds}",
      journal = {Science},
         year = 2021,
        month = mar,
       volume = {371},
       number = {6533},
        pages = {1046-1049},
          doi = {10.1126/science.abb3363},
archivePrefix = {arXiv},
       eprint = {2102.09091},
 primaryClass = {astro-ph.HE},
       adsurl = {https://ui.adsabs.harvard.edu/abs/2021Sci...371.1046M}
}

@ARTICLE{2023MNRAS.525.1498Z,
       author = {{Zhao}, Yue and {Gandhi}, Poshak and {Dashwood Brown}, Cordelia and {Knigge}, Christian and {Charles}, Phil A. and {Maccarone}, Thomas J. and {Nuchvanichakul}, Pornisara},
        title = "{Evidence for mass-dependent peculiar velocities in compact object binaries: towards better constraints on natal kicks}",
      journal = {\mnras},
         year = 2023,
        month = oct,
       volume = {525},
       number = {1},
        pages = {1498-1519},
          doi = {10.1093/mnras/stad2226},
archivePrefix = {arXiv},
       eprint = {2307.06430},
 primaryClass = {astro-ph.HE},
       adsurl = {https://ui.adsabs.harvard.edu/abs/2023MNRAS.525.1498Z}
}

@ARTICLE{2026ApJ..1005L..51A,
       author = {{Abac}, A.~G. and {Abouelfettouh}, I. and {Acernese}, F. and {Ackley}, K. and {Adamcewicz}, C. and {Adhicary}, S. and {Adhikari}, D. and {Adhikari}, N. and {Adhikari}, R.~X. and {Adkins}, V.~K. and et al.},
        title = "{GWTC-4.0: Population Properties of Merging Compact Binaries}",
      journal = {\apjl},
         year = 2026,
        month = jul,
       volume = {1005},
       number = {2},
          eid = {L51},
        pages = {L51},
          doi = {10.3847/2041-8213/ae771e},
archivePrefix = {arXiv},
       eprint = {2508.18083},
 primaryClass = {astro-ph.HE},
       adsurl = {https://ui.adsabs.harvard.edu/abs/2026ApJ..1005L..51A}
}

\clearpage
\section*{Supplementary Materials}
\setcounter{figure}{0}
\setcounter{table}{0}
\captionsetup[figure]{name=Supplementary Figure}
\captionsetup[table]{name=Supplementary Table}

\subsection*{Orbital fitting}

Supplementary Table~\ref{tab:orbit_suppl} lists additional fitted and derived parameters and convergence diagnostics for all four models.

\begin{table}[!h]
    \centering
    \caption{\textbf{Additional fitted parameters and fit statistics of AS~386.} Parameter estimates are reported as posterior medians and central 68\% credible intervals. Circular quantiles are used for angular parameters. The position offsets and orbital phases refer to the reference epoch J2017.5. The last row gives the largest rank-normalized $\hat{R}$ among all fitted parameters. We considered the chains to have converged when $\hat{R}<1.01$ \cite{2021BayAn..16..667V}.}
    \label{tab:orbit_suppl}
    \small
    \begin{tabular}{l|cccc}
        \toprule
        Parameter & \texttt{5p} & \texttt{rv} & \texttt{ast} & \texttt{ast+rv} \\
        \midrule
        $\Delta\alpha^\ast$ (mas) & $-0.0013^{+0.0063}_{-0.0060}$ & -- & $-0.0049^{+0.0089}_{-0.0096}$ & $-0.0059^{+0.0056}_{-0.0059}$ \\
        $\Delta\delta$ (mas) & $0.0018^{+0.0071}_{-0.0071}$ & -- & $-0.0094^{+0.0091}_{-0.0092}$ & $-0.0075^{+0.0062}_{-0.0061}$ \\
        $\mu_{\alpha^\ast}$ (mas yr$^{-1}$) & $-2.6857^{+0.0040}_{-0.0040}$ & -- & $-2.6825^{+0.0031}_{-0.0031}$ & $-2.6829^{+0.0031}_{-0.0031}$ \\
        $\mu_{\delta}$ (mas yr$^{-1}$) & $-4.8386^{+0.0047}_{-0.0048}$ & -- & $-4.8292^{+0.0038}_{-0.0038}$ & $-4.8297^{+0.0038}_{-0.0037}$ \\
        $\gamma$ (km s$^{-1}$) & -- & $-32.01^{+0.84}_{-0.83}$ & -- & $-32.03^{+0.82}_{-0.82}$ \\
        $\lambda$ (rad) & -- & -- & $2.488^{+0.296}_{-0.287}$ & $2.633^{+0.032}_{-0.032}$ \\
        $\phi$ (rad) & -- & $0.172^{+1.241}_{-1.401}$ & $0.014^{+1.980}_{-1.880}$ & $0.067^{+1.229}_{-1.337}$ \\
        $d$ (kpc) & $7.86^{+0.53}_{-0.46}$ & -- & $8.21^{+0.46}_{-0.41}$ & $8.27^{+0.45}_{-0.41}$ \\
        $\max(\hat{R})$ & 1.0017 & 1.0013 & 1.0020 & 1.0006 \\
        \bottomrule
    \end{tabular}
\end{table}

\subsection*{Priors and sampling}

Supplementary Table~\ref{tab:priors} lists the prior distributions and the models to which they apply. The proper-motion and parallax priors are centered on the \emph{Gaia} DR3 solutions with broadened uncertainties. For all orbital models, we adopted a uniform period prior within 5\% of the spectroscopic period reported by Khokhlov et al. \cite{2018ApJ...856..158K}. For the systemic velocity $\gamma$, we adopted a Gaussian prior with a mean of $-31.8$ km s$^{-1}$ and a standard deviation of $7.8$ km s$^{-1}$, three times the uncertainty reported by Khokhlov et al. \cite{2018ApJ...856..158K}.

For the \texttt{rv} model, we sampled $P$, $K_1$, $e$, $\omega$, $\phi$, $\gamma$, and $J_{\mathrm{RV}}$ directly. For the \texttt{ast} and \texttt{ast+rv} models, we adopted the mean longitude $\lambda=\omega+\phi$ at the reference epoch \cite{2009MNRAS.396.1737P} to improve sampling for nearly circular orbits. We also parameterized eccentricity and the argument of periastron using $\sqrt{e}\cos\omega$ and $\sqrt{e}\sin\omega$ \cite{2013PASP..125...83E}, while preserving the adopted prior on $e$.

For the \texttt{ast} model, we restricted $\Omega$ to $[0,\pi)$ because of the ambiguity in identifying the ascending node from astrometry alone. The \texttt{ast+rv} model uses the full range $[0,2\pi)$.

For each model, we ran 12 chains with 1000 warm-up steps per chain, retaining a total of 12000, 24000, 24000, and 36000 posterior samples after the warm-up steps for the \texttt{5p}, \texttt{rv}, \texttt{ast}, and \texttt{ast+rv} models, respectively.

\begin{table}[!h]
    \centering
    \caption{\textbf{Prior distributions of the model parameters.}
    $\mathcal{N}(\mu,\sigma)$ denotes a normal distribution with mean $\mu$ and standard deviation $\sigma$.
    $\mathcal{N}_{T}(\mu,\sigma;l,u)$ denotes its truncation to $[l,u]$.
    $\mathcal{U}$ and $\mathcal{LU}$ denote uniform and log-uniform distributions, respectively.
    $\mathcal{MLU}(l,r,u)$ denotes a modified log-uniform distribution over $[l,u]$ with transition scale $r$ \cite{2026A&A...714A.288B}.
    Angular priors are periodic.}
    \label{tab:priors}
    \small
    \begin{tabular}{llll}
        \toprule
        Parameter & Unit & Prior & Applicable models \\
        \midrule
        $\Delta\alpha^\ast,\Delta\delta$ & mas & $\mathcal{N}(0,5)$ & \texttt{5p}, \texttt{ast}, \texttt{ast+rv} \\
        $\mu_{\alpha^\ast}$ & mas yr$^{-1}$ & $\mathcal{N}(-2.6614,5)$ & \texttt{5p}, \texttt{ast}, \texttt{ast+rv} \\
        $\mu_\delta$ & mas yr$^{-1}$ & $\mathcal{N}(-4.8777,5)$
        & \texttt{5p}, \texttt{ast}, \texttt{ast+rv} \\
        $\varpi$ & mas & $\mathcal{N}_{T}(0.1471,1.5;0,5)$ & \texttt{5p}, \texttt{ast}, \texttt{ast+rv} \\
        $J_{\mathrm{AL}}$ & mas & $\mathcal{MLU}(0,0.01,10)$ & \texttt{5p}, \texttt{ast}, \texttt{ast+rv} \\
        \midrule
        $P$ & d & $\mathcal{U}(124.7103,137.8377)$ & \texttt{rv}, \texttt{ast}, \texttt{ast+rv} \\
        $e$ & -- & $\mathcal{N}_{T}(0.01,0.1;0,1)$ & \texttt{rv}, \texttt{ast}, \texttt{ast+rv} \\
        $a_0$ & mas & $\mathcal{MLU}(0,0.05,10)$ & \texttt{ast}, \texttt{ast+rv} \\
        $\cos i$ & -- & $\mathcal{U}(-1,1)$ & \texttt{ast}, \texttt{ast+rv} \\
        $\Omega$ & rad & $\mathcal{U}(0,\pi)$ & \texttt{ast} \\
        $\Omega$ & rad & $\mathcal{U}(0,2\pi)$ & \texttt{ast+rv} \\
        $\omega,\lambda$ & rad & $\mathcal{U}(0,2\pi)$ & \texttt{ast}, \texttt{ast+rv} \\
        $\omega,\phi$ & rad & $\mathcal{U}(0,2\pi)$ & \texttt{rv} \\
        \midrule
        $K_1$ & km s$^{-1}$ & $\mathcal{LU}(0.1,100)$ & \texttt{rv} \\
        $\gamma$ & km s$^{-1}$ & $\mathcal{N}(-31.8,7.8)$ & \texttt{rv}, \texttt{ast+rv} \\
        $J_{\mathrm{RV}}$ & km s$^{-1}$ & $\mathcal{MLU}(0,1,50)$ & \texttt{rv}, \texttt{ast+rv} \\
        \bottomrule
    \end{tabular}
\end{table}

\subsection*{Stellar mass estimates}

Supplementary Table~\ref{tab:evolution_mass} summarizes the primary mass estimates from the Geneva and MIST evolutionary models at the three adopted distances and the corresponding companion masses. All companion masses are calculated using the \texttt{ast+rv} orbital solution under the dark-companion assumption.

\begin{table}[!h]
    \centering
    \caption{\textbf{Evolutionary and companion mass estimates of AS~386.} All companion masses are derived from the \texttt{ast+rv} model under the dark-companion assumption.
    For fixed $M_1$, we adopt the listed central value of the primary mass and propagate only the uncertainties in the orbital solution.
    For variable $M_1$, we propagate the uncertainties in both the orbital solution and the primary mass estimate, accounting for the common dependence of $f_M$ and $M_1$ on parallax. The variable-$M_1$ estimates are obtained only for the distance determined in this work.
    Mass estimates are reported as medians and central 68\% intervals.
    }
    \label{tab:evolution_mass}
    \small
    \begin{tabular}{llcccc}
        \toprule
        Model & \shortstack{Distance source} & $d$ (kpc) & $M_1/M_{\odot}$ & \shortstack{$M_2/M_{\odot}$\\(fixed $M_1$)} & \shortstack{$M_2/M_{\odot}$\\(variable $M_1$)} \\
        \midrule
        Khokhlov et al. \cite{2018ApJ...856..158K} & Khokhlov et al. \cite{2018ApJ...856..158K} & 2.40 & 7.00 & $17.20^{+2.03}_{-1.68}$ & -- \\
        Geneva & Khokhlov et al. \cite{2018ApJ...856..158K} & 2.40 & $7.06^{+1.66}_{-1.22}$ & $17.25^{+2.03}_{-1.68}$ & -- \\
        Geneva & Zhao et al. \cite{2023MNRAS.525.1498Z} & 5.90 & $11.82^{+2.23}_{-2.07}$ & $21.13^{+2.28}_{-1.91}$ & -- \\
        Geneva & This work & 8.27 & $13.47^{+2.49}_{-3.07}$ & $22.33^{+2.36}_{-1.98}$ & $22.22^{+3.16}_{-2.91}$ \\
        MIST & Khokhlov et al. \cite{2018ApJ...856..158K} & 2.40 & $7.20^{+1.79}_{-1.40}$ & $17.37^{+2.04}_{-1.69}$ & -- \\
        MIST & Zhao et al. \cite{2023MNRAS.525.1498Z} & 5.90 & $12.22^{+3.27}_{-2.42}$ & $21.42^{+2.30}_{-1.93}$ & -- \\
        MIST & This work & 8.27 & $15.48^{+2.77}_{-3.35}$ & $23.72^{+2.45}_{-2.06}$ & $23.56^{+3.66}_{-3.05}$ \\
        \bottomrule
    \end{tabular}
\end{table}

\subsection*{Orbital fitting results}

The fitting results of the \texttt{ast} and \texttt{ast+rv} models are shown in Supplementary Figs.~\ref{fig:suppl_fit_ast} and \ref{fig:suppl_fit_ast_rv}, respectively.

\begin{figure}[!h]
    \centering
    \includegraphics[width=\textwidth]{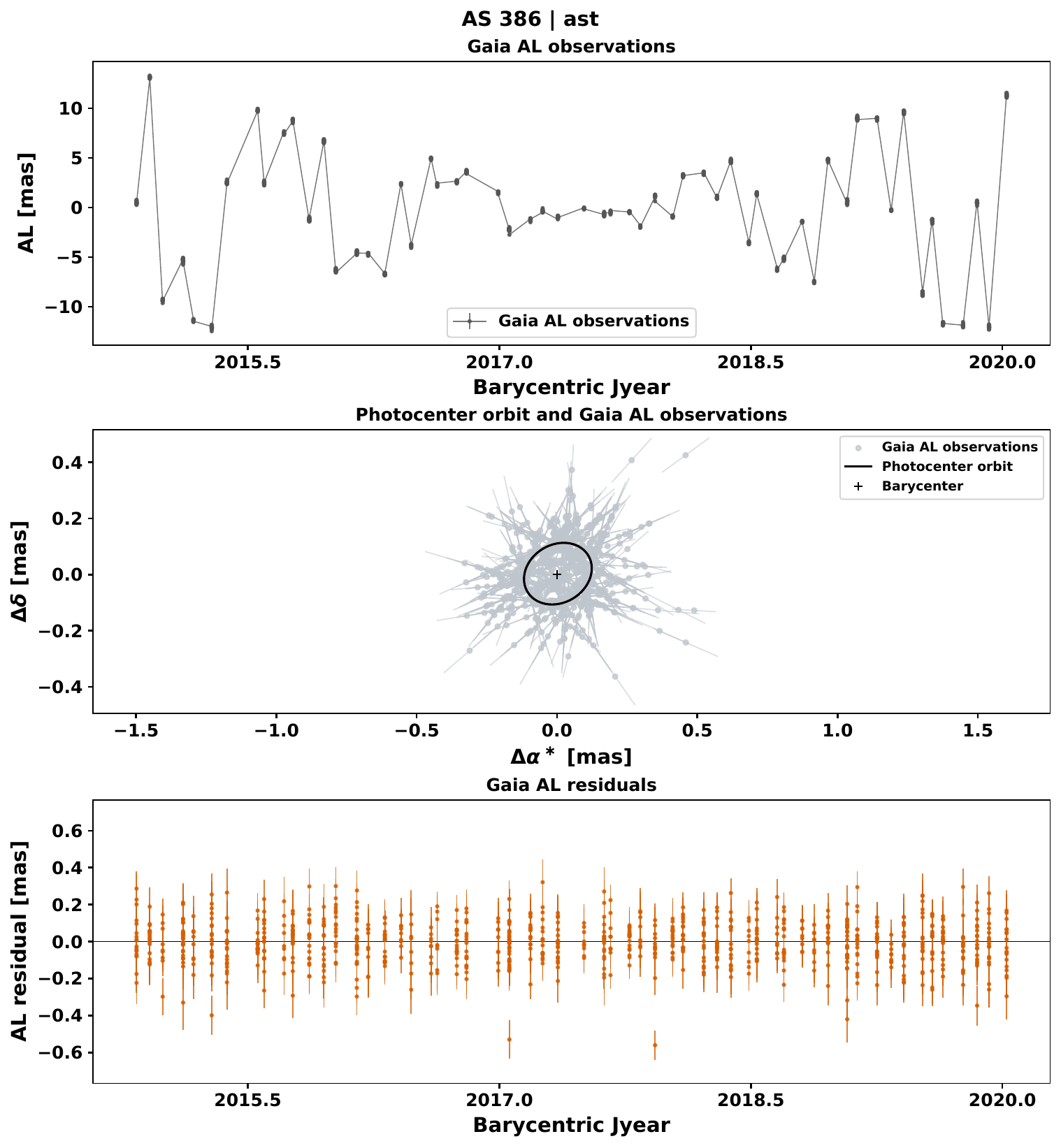}
    \caption{\textbf{Astrometric fitting results of the \texttt{ast} model.} From top to bottom, the panels show the \emph{Gaia} AL measurements, the fitted photocentric orbit, and the AL residuals. The grey points in the middle panel are constructed by projecting the AL residuals onto the sky plane and adding them to the fitted orbital positions at the observation epochs. The black curve represents the photocentric orbit, and the black cross marks the barycenter. The orbital curve and residuals are calculated using the posterior sample with the highest
    likelihood. The error bars represent the measurement uncertainties without the jitter term.}
    \label{fig:suppl_fit_ast}
\end{figure}

\begin{figure}[!h]
    \centering
    \includegraphics[width=\textwidth]{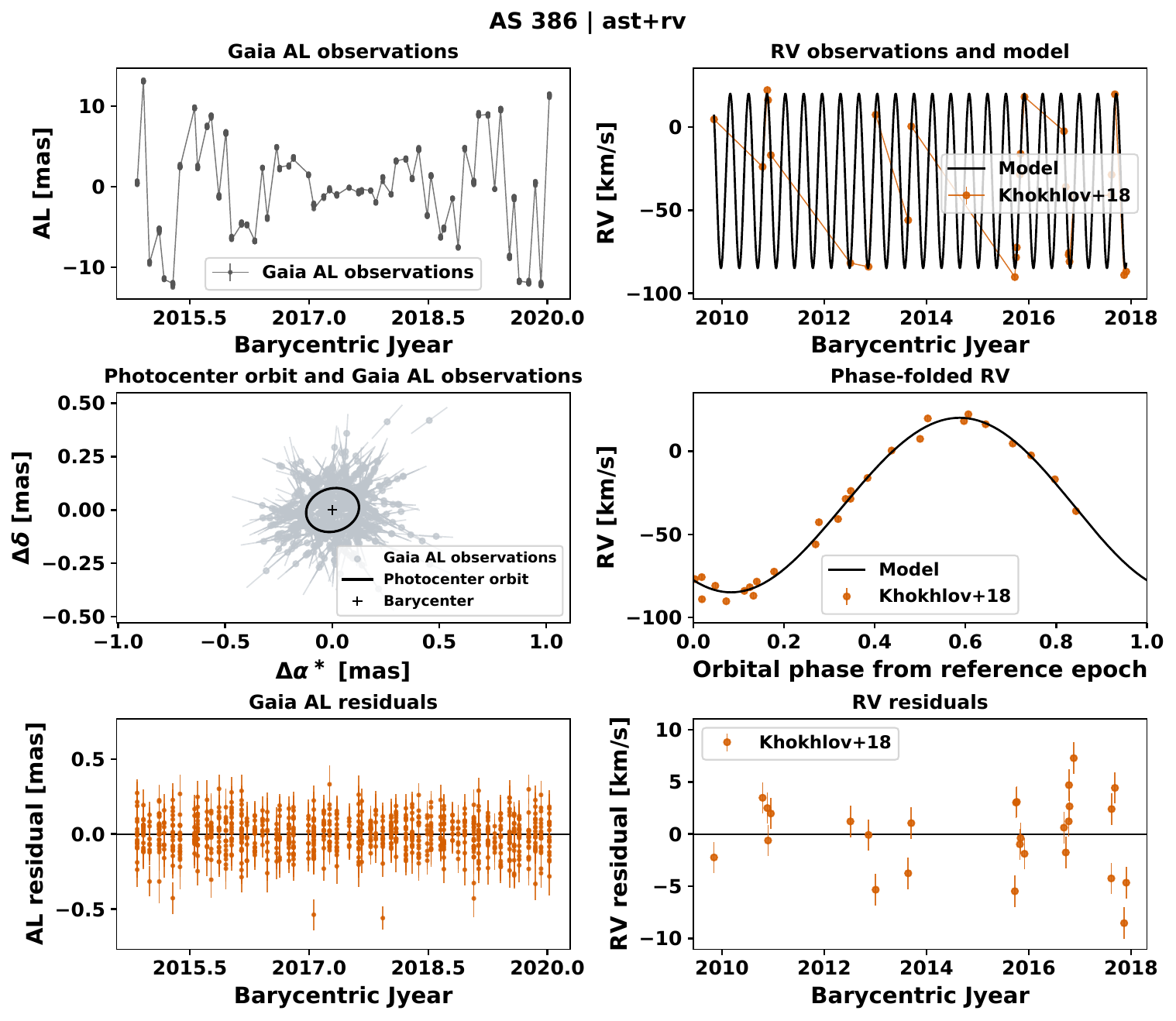}
    \caption{\textbf{Astrometric and spectroscopic fitting results of the \texttt{ast+rv} model.} The left column shows the \emph{Gaia} AL measurements, the fitted photocentric orbit, and the AL residuals, following the same conventions as Supplementary Fig.~\ref{fig:suppl_fit_ast}. The right column shows the RV measurements and fitted RV curve as a function of time, the phase-folded RV curve, and the RV residuals. The orbital phase is measured relative to the reference epoch J2017.5. The orbital curves and residuals are calculated using the posterior sample with the highest likelihood. The error bars represent the measurement uncertainties without the jitter terms.}
    \label{fig:suppl_fit_ast_rv}
\end{figure}

\subsection*{Posterior distributions}

\begin{figure}[!h]
    \centering
    \includegraphics[width=\textwidth]{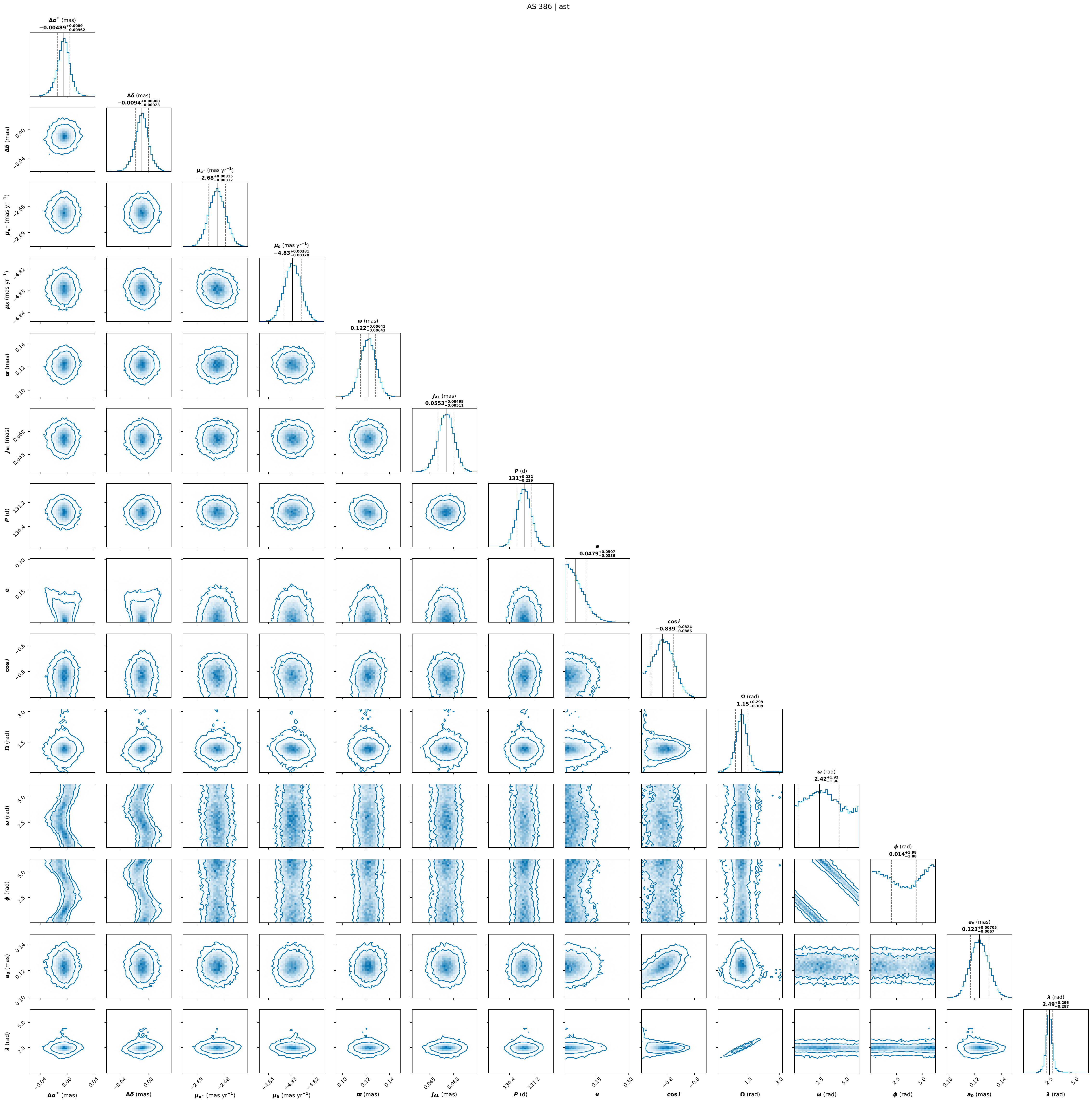}
    \caption{\textbf{Posterior distributions of the \texttt{ast} model.} The diagonal panels show the one-dimensional marginalized posterior distributions, with solid and dashed vertical lines indicating the medians and the 16th and 84th percentiles, respectively. The off-diagonal panels show the two-dimensional marginalized posterior distributions, with contours enclosing 80\% and 95\% of the posterior probability. Circular statistics are used for periodic angular parameters.}
    \label{fig:suppl_corner_ast}
\end{figure}

\begin{figure}[!h]
    \centering
    \includegraphics[width=\textwidth]{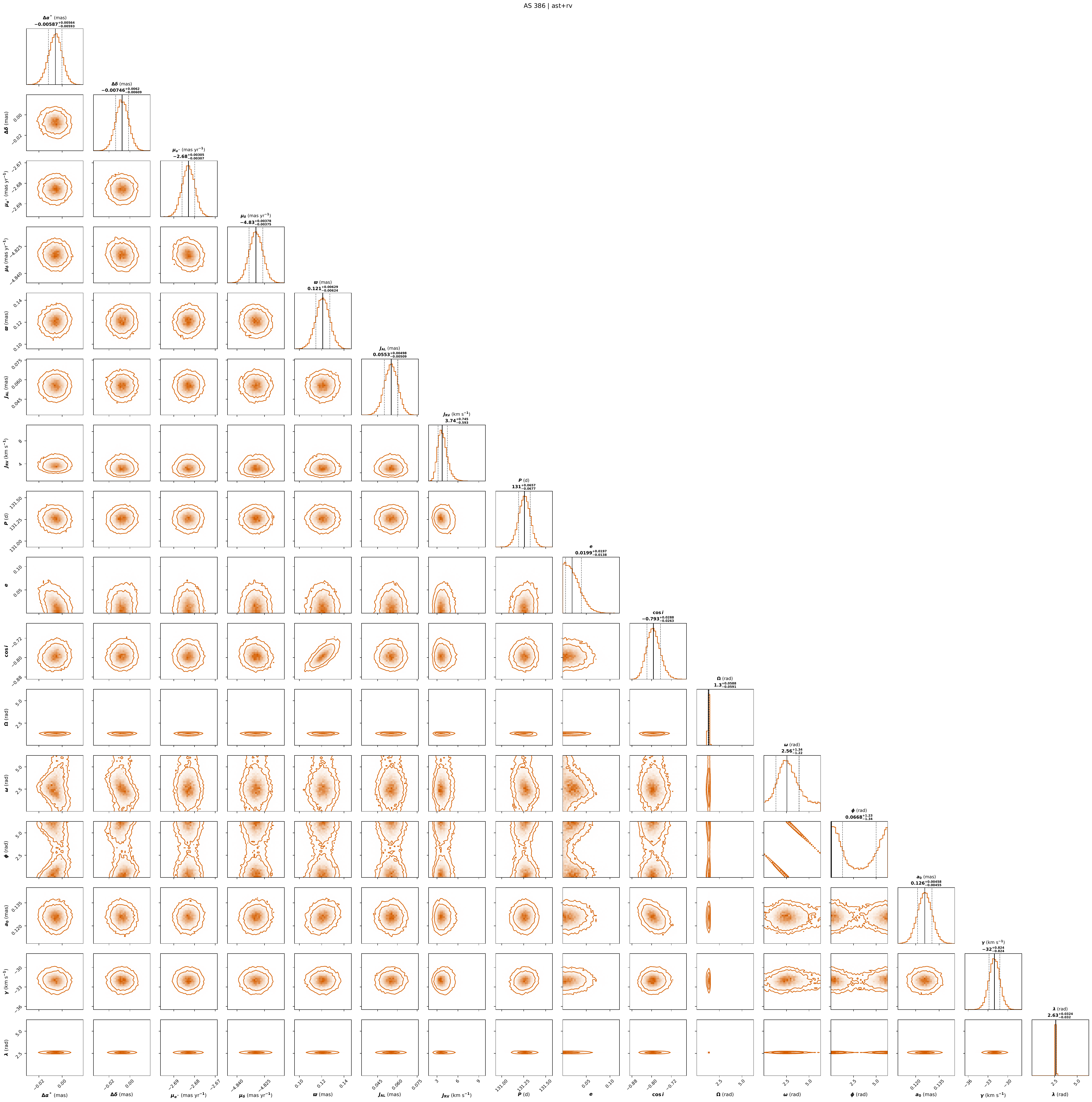}
    \caption{\textbf{Posterior distributions of the \texttt{ast+rv} model.} The plotting conventions are the same as in Supplementary Fig.~\ref{fig:suppl_corner_ast}.}
    \label{fig:suppl_corner_ast_rv}
\end{figure}

Supplementary Figs.~\ref{fig:suppl_corner_ast} and \ref{fig:suppl_corner_ast_rv} show the marginalized posterior distributions for the \texttt{ast} and \texttt{ast+rv} models, respectively. In the \texttt{ast} solution, the nearly circular orbit leaves periastron poorly defined. The resulting degeneracy between $\omega$ and $\phi$ leaves the individual angles poorly constrained, but their sum, the mean longitude at the reference epoch $\lambda$, is well constrained.

\end{document}